\documentclass[11pt]{article}
\usepackage[letterpaper,margin=1in]{geometry}
\usepackage[T1]{fontenc}
\usepackage{lmodern,amsmath,amssymb,amsthm,booktabs,microtype,enumitem,array}
\usepackage[hidelinks]{hyperref}
\usepackage{longtable}

\newtheorem{theorem}{Theorem}[section]
\newtheorem{lemma}[theorem]{Lemma}
\newtheorem{proposition}[theorem]{Proposition}
\newtheorem{corollary}[theorem]{Corollary}
\newtheorem{conjecture}[theorem]{Conjecture}
\theoremstyle{definition}

\newtheorem{example}[theorem]{Example}
\newtheorem{problem}{Problem}
\theoremstyle{remark}
\newtheorem{remark}[theorem]{Remark}

\newcommand{\PS}{\mathsf{PSPACE}}
\newcommand{\Ptime}{\mathsf{P}}
\newcommand{\BPP}{\mathsf{BPP}}
\newcommand{\PP}{\mathsf{PP}}
\newcommand{\MA}{\mathsf{MA}}
\newcommand{\NP}{\mathsf{NP}}
\newcommand{\CeqP}{\mathsf{C_{=}P}}
\newcommand{\GapP}{\mathsf{GapP}}
\newcommand{\sharpP}{\#\mathsf{P}}
\newcommand{\F}{\mathbb F}
\newcommand{\E}{\mathbb E}
\newcommand{\eps}{\varepsilon}
\newcommand{\eqr}[1]{\mathrel{\sim_{#1}}}
\newcommand{\neqr}[1]{\mathrel{\not\sim_{#1}}}
\newcommand{\TV}{d_{\mathrm{TV}}}

\title{Causal distance: comparing randomized computations\\ that must be matched in time}
\author{Sebastian Ben Daniel\\ \small Ben-Gurion University of the Negev\\ \small\texttt{sebastia@post.bgu.ac.il}}
\date{7 December 2026}

\begin{document}
\maketitle

\begin{abstract}
Two randomized programs can produce identically distributed outputs while committing to them at different moments: one reads its answer off the first coin, the other off the last. Comparing output distributions cannot see this. Before each fair input bit arrives, let a matching of the two runs choose, from the two pasts only, whether the second tape copies that bit or flips it. The \emph{causal distance} is the least probability that the outputs then disagree. On $N$ fair bits it is Hamming distance minimized over automorphisms of the complete binary tree, the dyadic case of the adapted (bicausal) Wasserstein distance, and distance zero is isomorphism of labelled trees.

We prove that the prediction-process rank hierarchy on $N$ fair bits has exactly $\lfloor N/2\rfloor$ levels, against $N-1$ for general processes, and that at even height $2r$ exactly one pair of orbits agrees through rank $r-1$, at distance $2^{-r}$. We show what the distance measures. The value of an interactive proof is an affine function of the distance between two explicit programs. Deciding whether a coupling computed by small circuits reaches a given disagreement is $\mathsf{MA}$-complete at inverse-polynomial gaps and $\mathsf{NP}^{\mathsf{PP}}$-complete in general. Exact memory after time-respecting recoding is the number of residual types, and a computation far from its complement must reveal its output gradually. We then map the complexity of computing the distance, where reading the random bits out of time order is the main source of hardness: exact polynomial-time algorithms for chronological branching programs, $\mathsf{PSPACE}$-completeness at several gaps, the picture for polynomials of degree two and three over $\mathbb F_2$, counting-hierarchy bounds, and an unconditional query lower bound. We close with open problems.
\end{abstract}

\tableofcontents

\section{Introduction}\label{sec:intro}

\subsection{Two programs, one coin}

Let $X=(X_1,\dots,X_N)$ be independent fair bits that arrive one at a time. Consider the programs
\[
 F(X)=X_1,\qquad G(X)=X_N .
\]
with $N\ge2$. Both output a fair bit, so no test on output distributions distinguishes them. Yet they behave differently in time: $F$ knows its answer after the first step, $G$ only at the last. Suppose we run the two programs side by side and try to make them agree under one rule: before the next fair input bit arrives, the matching chooses whether the second tape copies it or flips it, and the choice may depend on everything both tapes have shown so far. Then the second program's answer is a fresh fair bit at time $N$, independent of everything before it, including $X_1$, and the two answers disagree with probability exactly $1/2$, which is what two independent runs give. The rule matters. If the second tape could simply be set to $Y_1=U$ for an independent fair $U$ and $Y_N=X_1$, both tapes would still be uniform and the answers would always agree; what the rule forbids is choosing a bit of the second tape after seeing the first tape's bit at the same time.

By contrast, $F'(X)=X_1\oplus X_2\oplus\dots\oplus X_N$ and $G(X)=X_N$ can be made to agree on every run: let the second tape copy the first except at time $N$, where it flips $X_N$ by the parity of $X_1,\dots,X_{N-1}$. This is legal because the flip uses only the past, and it maps the uniform distribution to itself.

These two examples are the subject of this paper. A \emph{causal coupling} builds a second tape $Y$ bit by bit,
\begin{equation}\label{eq:coupling}
 Y_i=X_i\oplus e_i(X_1,\dots,X_{i-1}),
\end{equation}
with arbitrary flip functions $e_i$. The \emph{causal distance} between programs $F$ and $G$ with outputs in a common finite set is
\[
 d(F,G)=\min_{e}\Pr\bigl[F(X)\ne G(Y)\bigr].
\]
The deterministic couplings \eqref{eq:coupling} are exactly the automorphisms of the complete rooted binary tree of depth $N$, so $d$ is Hamming distance between truth tables minimized over tree automorphisms. In the language of stochastic analysis it is the adapted, or bicausal, optimal transport cost between the two output processes on the dyadic filtration, with cost $\mathbf 1\{F(x)\ne G(y)\}$; its zero set is isomorphism of labelled complete binary trees. The distance itself is not new; Section~\ref{sec:related} gives its history. What we study is the distance as a measure of \emph{computations}: which programs are close, what it costs to compute the distance from a description of the programs, and what the distance tells us about interaction, memory and commitment.

\subsection{Why the time order matters}\label{sec:why}

Comparisons of randomized programs usually look at their output distributions. Total variation answers the question whether some joint run of the two programs agrees with high probability, when the joint run may look at the whole random input before deciding anything. Many settings do not allow that.

\paragraph{Randomness that is consumed online.} A program that reads a random stream (a hardware source, a public beacon, the coins of a simulation that is replayed later) cannot wait for the end of the stream before it acts. Two implementations of the same randomized procedure are interchangeable in such a system when there is a translation of the stream, computed online, under which they agree run by run. Distance zero is exactly this: an online recoding of the randomness that preserves its law and makes the outputs equal on every run. A small distance says that such a recoding exists up to a small probability of disagreement. The first example shows that equal output distributions are far from sufficient, and the second that very different programs can be equivalent.

\paragraph{Interaction is transport that respects time.} In a public-coin interactive proof the prover answers each challenge knowing only the past. In a causal coupling the flip $e_i$ is chosen knowing only the past. Section~\ref{sec:interaction} makes the correspondence exact: there are explicit programs whose distance is an affine function of the value of a given protocol, so the soundness of the protocol becomes the statement that no time-respecting matching can close a gap. This gives a supply of hard instances and, conversely, a way to read couplings as strategies.

\paragraph{Memory after recoding.} How many bits of memory does a streaming computation need if we may first recode its random input in any way that respects time? At a fixed time the answer is the number of distinct residual types (Section~\ref{sec:memory}), and for random access the constants can be computed exactly. A simple case already shows the effect: testing whether two consecutive $m$-bit words are equal needs $2^m$ states at the midpoint, but after the recoding $(x,y)\mapsto(x,y\oplus x)$ the task is to test whether the second word is zero, which needs one state at the midpoint and two afterwards.

\paragraph{When a computation reveals its output.} The distance between two balanced programs is controlled by how the conditional means of their outputs move over time (Section~\ref{sec:energy}). In particular a program can be far from its own complement only if no single time step reveals much of its output; the converse fails. The movement of the conditional mean is also the quantity that coin-flipping attacks exploit.

\paragraph{Computing adapted transport.} Adapted Wasserstein distances are used in mathematical finance and multistage stochastic optimization to compare scenario trees, and they are computed by backward dynamic programming. On the dyadic filtration the dynamic program runs over pairs of states, so it is efficient when the processes have few states in time order (Theorem~\ref{thm:obdd}). The complexity results below say what happens otherwise: for processes given by small circuits, or by small programs that read their randomness out of order, the exact problem and several approximate versions are $\PS$-complete.

\subsection{What this paper contains}

This paper sets up the framework, explains its uses, and gives a map of results. The following are proved in full here.
\begin{itemize}[leftmargin=1.2em]
\item The exact length of the rank hierarchy, with the unique threshold pair at even height (Theorem~\ref{thm:K}).
\item The complexity of size-bounded couplings: $\MA$-complete at inverse-polynomial gaps and $\NP^{\PP}$-complete with arbitrary rational thresholds (Theorem~\ref{thm:sizecoupling}).
\item Exact distance for chronological branching programs, and the effect of reading bits out of time order (Theorems~\ref{thm:obdd} and~\ref{thm:order}, proofs in Appendix~\ref{app:proofs}).
\item The basic properties, the address lemma, the one-step coupling bound and its consequence for the distance to the complement (Proposition~\ref{prop:onestep} and Corollary~\ref{prop:complement}), lifting, and the counting-hierarchy bound for each rank (Proposition~\ref{prop:rankCH}).
\end{itemize}
Other results are proved in five companion papers~\cite{CORE,QUAD,CUB,RANK,MEM}: the complexity of the distance, quadratic programs and energy, cubic programs, ranks and cuts, and memory. We state their results with the idea of the proof and a theorem-level pointer. Two further papers apply the hardness theorems: to Markovian couplings of Markov chains~\cite{MC} and to robust pricing of an exchange option~\cite{EX}.

The map has three parts.
\begin{itemize}[leftmargin=1.2em]
\item \emph{Structure.} Orbits, residual types, the energy profile, the prediction-process ranks of Hoover and Keisler, and cut types. The rank hierarchy on $N$ bits has exactly $\lfloor N/2\rfloor$ levels (Theorem~\ref{thm:K}); the cut hierarchy has $N-2$ (Theorem~\ref{thm:cuts}); every fixed rank misses pairs at distance $\frac12-O(\log N/N)$ (Theorem~\ref{thm:tower}).
\item \emph{Algorithms and hardness.} Exact distance is in $\PS$ for every representation that can be evaluated in polynomial space, and in polynomial time for two explicit ordered branching programs that read in time order. Reading $O(\log N)$ bits early already gives $\PS$-completeness. For balanced circuits, deciding $d=0$ against $d\ge\frac12-\frac\lambda N$ is $\PS$-complete for every $\lambda>\frac12$ and in $\BPP$ for $\lambda=\frac1{256}$, so only the constant is open. In the query model the hard end is unconditional but sits at $\frac12-O(N^{-1/2})$, and the window between $N^{-1}$ and $N^{-1/2}$ is open.
\item \emph{Low degree.} For polynomials over $\F_2$: degree two is easy, with an exact packing staircase; degree three is $\PS$-complete for the exact zero test and at gap $c\,2^{-\log^*N}$, and in $\Ptime$ at every fixed gap by a causal junta theorem, with intermediate vanishing gaps open; degree four is $\PS$-complete at a gap that tends to zero more slowly.
\end{itemize}
Section~\ref{sec:open} lists open problems. None of the results stated as theorems depends on a conjecture.

\paragraph{Organization.} Section~\ref{sec:defs} gives definitions and basic facts. Section~\ref{sec:structure} treats invariants and proves Theorem~\ref{thm:K}. Section~\ref{sec:uses} develops the four uses sketched above, including Theorem~\ref{thm:sizecoupling}. Section~\ref{sec:map} is the complexity map. Section~\ref{sec:related} discusses related work and Section~\ref{sec:open} open problems. Appendix~\ref{app:proofs} contains proofs of map results not written up elsewhere.

\section{Definitions and first properties}\label{sec:defs}

\subsection{Tapes, couplings and the distance}

A \emph{tape} is a string $X=(X_1,\dots,X_N)$ of independent fair bits; bit $X_i$ arrives at time $i$. A \emph{program} is a function $F:\{0,1\}^N\to\Sigma$ into a finite set; it may be given by a circuit, a decision tree, a branching program or a polynomial over $\F_2$, and it may read its input in any order. The time order of the tape is fixed and is the only order the couplings must respect. $F$ is \emph{balanced} if $\Sigma=\{0,1\}$ and $\Pr[F(X)=1]=1/2$.

A \emph{causal coupling} is given by flip functions $e_i:\{0,1\}^{i-1}\to\{0,1\}$ as in \eqref{eq:coupling}. Since $Y_{<i}$ is a function of $X_{<i}$, letting $e_i$ read $Y_{<i}$ as well changes nothing. A \emph{randomized} causal coupling lets $e_i$ also read private random bits.

\begin{lemma}\label{lem:basic}
\begin{enumerate}[label=(\alph*),nosep]
\item The maps $X\mapsto Y$ of \eqref{eq:coupling} are exactly the automorphisms of the complete rooted binary tree of depth $N$, acting on its leaves. Each preserves the uniform distribution.
\item A randomized causal coupling is a mixture of deterministic ones, so it achieves no smaller disagreement.
\item For prefixes $u,u'$ of length $i$ let $c(u,u')$ be the least number of disagreeing leaf pairs over automorphisms between the subtrees below $u$ and below $u'$. Then $c(u,u')=\mathbf 1\{F(u)\ne G(u')\}$ for $i=N$, and for $i<N$
\[
 c(u,u')=\min\bigl\{c(u0,u'0)+c(u1,u'1),\ c(u0,u'1)+c(u1,u'0)\bigr\}.
\]
Moreover $d(F,G)=2^{-N}c(\varnothing,\varnothing)$.
\end{enumerate}
\end{lemma}

\begin{proof}
(a) Choosing $e_i(u)$ for each prefix $u$ is choosing, at the node $u$, whether to exchange its two children; every automorphism of the rooted tree is such a choice. (b) Fix the private bits; what remains is a deterministic coupling, and an average is at least the minimum. (c) An automorphism that maps $u$ to $u'$ either keeps or exchanges the children, then acts independently below the two pairs. Each leaf has probability $2^{-N}$.
\end{proof}

Evaluated depth first, the recursion in (c) uses $N$ levels and counts of $O(N)$ bits, so $d(F,G)$ can be computed in polynomial space whenever $F$ and $G$ can be evaluated in polynomial space.

\begin{proposition}\label{prop:metric}
Let $F,G,H$ have outputs in a common set $\Sigma$.
\begin{enumerate}[label=(\alph*),nosep]
\item $d$ is a pseudometric: $d(F,G)=d(G,F)$ and $d(F,H)\le d(F,G)+d(G,H)$. It is invariant under causal recoding: $d(F\circ\pi,G\circ\pi')=d(F,G)$ for tree automorphisms $\pi,\pi'$.
\item $d(F,G)=0$ if and only if the trees labelled by $F$ and $G$ are isomorphic as rooted binary trees.
\item $\TV(F(X),G(X))\le d(F,G)$.
\item If $F$ and $G$ are balanced then $d(F,G)\le 1/2$.
\end{enumerate}
\end{proposition}

\begin{proof}
(a) The automorphisms form a group: inverses give symmetry and composition gives the triangle inequality. (b) The minimum is over a finite set, so $d=0$ is attained by an automorphism. (c) Under any coupling $Y$ is uniform, and the probability that two random variables differ is at least the total variation between their laws. (d) Let every $e_i$ be a fresh private fair bit. Then $Y$ is uniform and independent of $X$, the disagreement is $1/2$, and (b) of Lemma~\ref{lem:basic} gives $d\le1/2$.
\end{proof}

We call the orbit of $F$ under tree automorphisms its \emph{type}. The type is represented by a canonical form that sorts the two children of every node recursively, as in the Aho--Hopcroft--Ullman encoding of unordered trees \cite{AHU}. Counting the types shows how much the time structure refines the output distribution. Write $a(N)$ for the number of types of Boolean functions on $N$ bits. A type of height $N+1$ is an unordered pair of types of height $N$, so
\[
 a(0)=2,\qquad a(N+1)=\frac{a(N)\bigl(a(N)+1\bigr)}2 ,
\]
giving $2,3,6,21,231,26796,\dots$, a doubly exponential sequence (OEIS A007501), while the output distribution takes only $2^N+1$ values.

\subsection{Three examples and the address lemma}

\begin{example}[Dictators]\label{ex:dict}
For $i<j$, $d(X_i,X_j)=1/2$. Under any coupling, $Y_j=X_j\oplus e_j(X_{<j})$ and $X_j$ is independent of $X_{<j}$, which determines $X_i$; so $\Pr[X_i=Y_j\mid X_{<j}]=1/2$.
\end{example}

\begin{example}[Parity]\label{ex:parity}
$d(X_1\oplus\dots\oplus X_N,\ X_N)=0$, by $e_N=X_1\oplus\dots\oplus X_{N-1}$ and $e_i=0$ for $i<N$. More generally, $d(F,G)=0$ whenever $G(x)=F(x_1,\dots,x_{i-1},x_i\oplus h(x_{<i}),x_{i+1},\dots,x_N)$.
\end{example}

\begin{example}[Equality]\label{ex:eq}
Let $x,y$ be consecutive $m$-bit words, $F=\mathbf 1\{x=y\}$ and $G=\mathbf 1\{y=0\}$. The recoding $y\mapsto y\oplus x$ is causal, so $d(F,G)=0$. A one-pass program for $F$ needs $2^m$ states after reading $x$; one for $G$ needs one state there and two afterwards.
\end{example}

The next lemma is the workhorse of the hardness results. It turns the question whether two coloured prefixes can be matched into Boolean distance at an exact rate.

\begin{lemma}[Address lemma]\label{lem:address}
Let $n<N$, $K=N-n$, and let $a,b:\{0,1\}^n\to[K]$ be any functions. Put
\[
 F(x)=x_{n+a(x_{\le n})},\qquad G(y)=y_{n+b(y_{\le n})}.
\]
Then $F$ and $G$ are balanced and
\[
 d(F,G)=\tfrac12\bigl(1-p^*\bigr),\qquad p^*=\max_e\Pr\bigl[a(X_{\le n})=b(Y_{\le n})\bigr],
\]
the maximum over causal couplings of the first $n$ bits.
\end{lemma}

\begin{proof}
Balance holds because the output is a suffix bit at an address fixed before the suffix begins. Fix a coupling and condition on the first $n$ bits of both tapes, which fixes the addresses $\alpha=n+a(X_{\le n})$ and $\beta=n+b(Y_{\le n})$. If $\alpha<\beta$ then $X_\beta$ is independent of $X_{<\beta}$, which determines both $X_\alpha$ and $e_\beta$, so $\Pr[X_\alpha=Y_\beta\mid X_{<\beta}]=1/2$. The case $\alpha>\beta$ is symmetric. So the conditional disagreement is exactly $1/2$ on unequal addresses and at least $0$ on equal ones, and $d\ge\frac12(1-p^*)$. Conversely, run an optimal coupling on the first $n$ bits and the identity on the suffix.
\end{proof}

\subsection{Invariants}\label{sec:invariants}

Fixing a prefix $u$ of length $i$ leaves the \emph{residual} $F_u$ on the remaining bits. The following invariants of the type of $F$ are used throughout.

\paragraph{Energy profile.} For Boolean $F$ write $m_F(u)$ for the conditional mean of the sign $(-1)^{F}$ after prefix $u$, and for $|u|=i-1$ put
\[
 a_i(u)=\tfrac12\bigl(m_F(u1)-m_F(u0)\bigr),\qquad v_i(F)=\E_u\,a_i(u)^2 ,
\]
with $u$ uniform. The increments of the martingale $m_F$ have squares $a_i^2$, so $\sum_iv_i(F)=1-m_F(\varnothing)^2=4p(1-p)$ with $p=\Pr[F=1]$; for balanced $F$ the sum is $1$. The profile $(v_1,\dots,v_N)$ records when, on average, the computation reveals its output.

\paragraph{Ranks.} Rank $0$ of a node is its height and its conditional mean. Rank $k+1$ of a node is the law of the sequence of rank-$k$ values seen along the path from that node to a uniformly random leaf below it. This is the prediction-process hierarchy of Hoover and Keisler \cite{HK}, specialized to the dyadic filtration and a single terminal bit; rank $1$ corresponds to Aldous's prediction process, and the energy profile is a function of rank $1$ at the root. Write $R_k(F)$ for rank $k$ at the root and $\kappa(N)$ for the least $k$ such that $R_k(F)=R_k(G)$ implies $d(F,G)=0$ for all $F,G$ on $N$ bits.

\paragraph{Cut distances.} For a set $C$ of cut times, cut the tape into blocks at the times in $C$. A $C$-coupling may apply to each block any permutation of its values, chosen as a function of the earlier blocks of both tapes; $d_C$ is the least disagreement over $C$-couplings. With no cuts, $d_\varnothing$ is the total variation between the output laws; with all $N-1$ cuts, $d_C=d$; and $d_C$ increases with $C$. So the cut distances interpolate between comparing output distributions and comparing computations.

\paragraph{Representations.} We consider truth tables, decision trees, ordered binary decision diagrams (OBDDs, one pass or several, in time order or another order), polynomials over $\F_2$ of bounded degree, and circuits. Hardness and algorithms depend strongly on the representation, because the explicit problem on truth tables is easy: $d=0$ is isomorphism of explicit trees, and Lemma~\ref{lem:basic}(c) computes $d$ in time polynomial in $2^N$.

\section{Structure: ranks, cuts and types}\label{sec:structure}

\subsection{The rank hierarchy has exactly half the depth}

By Theorem~4.11 of Bartl, Beiglb\"ock and Pammer \cite{BBP}, for processes with $N$ time steps equality of rank $N-1$ is equality of all ranks and is the same as adapted Wasserstein distance zero, and their Theorem~7.1 shows that $N-1$ cannot be lowered in general. On the dyadic Boolean class half the depth suffices, and the extremal pair is unique when $N$ is even.

Identify a type of height $h$ with an isomorphism class of complete binary trees of height $h$ with leaves labelled $0,1$, and write $T=\{A,B\}$ for the type with children $A,B$. For a uniformly random root-to-leaf path $T=T_0,T_1,\dots,T_h$ let $R_0(T)$ be the height and the fraction of $1$-leaves (an affine function, $(1-m)/2$, of the conditional mean $m\in[-1,1]$ of $(-1)^F$ used in Section~\ref{sec:invariants}), and for $k\ge1$ let $R_k(T)=\mu^k_T$ be the law of $(R_{k-1}(T_0),\dots,R_{k-1}(T_h))$. Write $T\eqr kT'$ if $R_k(T)=R_k(T')$. Prepending a value $\rho$ to every path is written $\delta_\rho\otimes\cdot$, so for $T=\{A,B\}$
\begin{equation}\label{eq:rankrec}
 \mu^k_T=\delta_{R_{k-1}(T)}\otimes\tfrac12\bigl(\mu^k_A+\mu^k_B\bigr).
\end{equation}
Every path in the support of $\mu^k_T$ starts with $R_{k-1}(T)$, so $\eqr k$ refines $\eqr{k-1}$. Define the \emph{selector pairs}
\begin{gather*}
 F_1=\{\{0,0\},\{1,1\}\},\qquad G_1=\{\{0,1\},\{0,1\}\},\\
 F_{r+1}=\{\{F_r,F_r\},\{G_r,G_r\}\},\qquad G_{r+1}=\{\{F_r,G_r\},\{F_r,G_r\}\}.
\end{gather*}
So $F_1=x_1$ and $G_1=x_2$; $F_{r+1}$ uses its first bit to choose between $F_r$ and $G_r$, and $G_{r+1}$ uses its second bit. These are the dyadic form of the construction of \cite{BBP}, in which a fair coin is learnt by one process one step before the other.

\begin{theorem}\label{thm:K}
$\kappa(h)=\lfloor h/2\rfloor$ for all $h\ge0$. Moreover, for every $r\ge1$ the only two distinct types of height $2r$ that agree on ranks $0,\dots,r-1$ are $F_r$ and $G_r$, and $d(F_r,G_r)=2^{-r}$.
\end{theorem}

The proof uses three facts.

\begin{lemma}[Decomposition]\label{lem:dec}
Let $k\ge1$ and let $T=\{A,B\}$, $T'=\{C,D\}$ have the same height. Then $T\eqr kT'$ if and only if $\mu^k_A+\mu^k_B=\mu^k_C+\mu^k_D$. Moreover:
\begin{enumerate}[label=(\alph*),nosep]
\item if $A\neqr{k-1}B$ (a \emph{split} node), the sum determines the multiset $\{\mu^k_A,\mu^k_B\}$;
\item a split node and an \emph{unsplit} node ($A\eqr{k-1}B$) are never $\eqr k$-equivalent.
\end{enumerate}
\end{lemma}

\begin{proof}
First, $R_j(T)$ is a function of the multiset $\{R_j(A),R_j(B)\}$ for every $j\ge0$: for $j=0$ the mean of $T$ is the average of the means, and for $j\ge1$ use \eqref{eq:rankrec}, noting that $R_{j-1}(T)$ is by induction a function of $\{R_{j-1}(A),R_{j-1}(B)\}$ and that $R_{j-1}(A)$ is the first coordinate of every path in the support of $\mu^j_A$. Now the first coordinates of the support of $\mu^k_A+\mu^k_B$, with their masses, give the multiset $\{R_{k-1}(A),R_{k-1}(B)\}$, hence $R_{k-1}(T)$, hence $\mu^k_T$ by \eqref{eq:rankrec}. Conversely $\mu^k_T$ gives $\frac12(\mu^k_A+\mu^k_B)$ by deleting the first coordinate. For (a), split the sum according to the first coordinate. For (b), the sum has two distinct first coordinates in the split case and one in the unsplit case.
\end{proof}

\begin{lemma}[Propagation]\label{lem:prop}
If $\eqr{k-1}$ is equality of types at height $h$, then $\eqr k$ is equality of types at height $h+1$.
\end{lemma}

\begin{proof}
Let $\{A,B\}\eqr k\{C,D\}$. In the split case, $\{[A]_k,[B]_k\}=\{[C]_k,[D]_k\}$ by Lemma~\ref{lem:dec}(a), and $\eqr k$ refines $\eqr{k-1}$, which is equality at height $h$. In the unsplit case $A=B$ and $C=D$, so $2\mu^k_A=2\mu^k_C$, hence $A\eqr kC$ and $A=C$.
\end{proof}

\begin{lemma}[Selector pairs]\label{lem:sel}
For $r\ge1$, $F_r\eqr{r-1}G_r$ and $F_r\neqr rG_r$.
\end{lemma}

\begin{proof}
For $r=1$ both have mean $1/2$, the children of $F_1$ have means $0$ and $1$ (split at rank $1$) and those of $G_1$ are equal (unsplit), so Lemma~\ref{lem:dec}(b) separates them. Assume the claim for $r$ and write $X=F_r$, $Y=G_r$. Since $X\eqr{r-1}Y$, the nodes $\{X,X\}$, $\{Y,Y\}$, $\{X,Y\}$ have the same rank $r-1$, say $\rho$ (by Lemma~\ref{lem:dec}, or by comparing means if $r=1$). By \eqref{eq:rankrec},
\[
 \mu^r_{\{X,X\}}+\mu^r_{\{Y,Y\}}=\delta_\rho\otimes\bigl(\mu^r_X+\mu^r_Y\bigr)=2\mu^r_{\{X,Y\}},
\]
so $F_{r+1}\eqr rG_{r+1}$. On the other hand $\mu^r_{\{X,X\}}=\delta_\rho\otimes\mu^r_X\ne\delta_\rho\otimes\mu^r_Y=\mu^r_{\{Y,Y\}}$ because $X\neqr rY$. So the root of $F_{r+1}$ is split at rank $r+1$ while the root of $G_{r+1}$ is not, and Lemma~\ref{lem:dec}(b) gives $F_{r+1}\neqr{r+1}G_{r+1}$.
\end{proof}

\begin{proof}[Proof of Theorem~\ref{thm:K}]
Heights $0$ and $1$ are separated by the mean. For $r\ge1$ let $H(r)$ be the statement: at height $2r$, (a) $\eqr r$ is equality of types, and (b) the only nontrivial class of $\eqr{r-1}$ is $\{F_r,G_r\}$.

\emph{Base.} The six types of height $2$ have means $0,\frac14,\frac12,\frac12,\frac34,1$; the two of mean $\frac12$ are $F_1$ and $G_1$, which Lemma~\ref{lem:sel} separates at rank $1$.

\emph{Step 1: $\eqr r$ is equality at height $2r+1$.} Let $\{A,B\}\eqr r\{C,D\}$ at height $2r+1$. If the nodes are split, use Lemma~\ref{lem:dec}(a) and $H(r)$(a). If they are unsplit, $A\eqr{r-1}B$ and $C\eqr{r-1}D$, and all four share one value of rank $r-1$. By $H(r)$(b) each pair is $\{Z,Z\}$ or a pair from $\{F_r,G_r\}$, so the sums $\mu^r_A+\mu^r_B$ are among $2\mu^r_Z$, $\mu^r_{F_r}+\mu^r_{G_r}$, $2\mu^r_{F_r}$, $2\mu^r_{G_r}$. Two sums $2\mu^r_Z=2\mu^r_{Z'}$ give $Z=Z'$ by $H(r)$(a). A singleton class $\{Z\}$ does not share its rank-$(r-1)$ value with $F_r$, so $2\mu^r_Z$ is never compared with the last three. Among the last three, equality of two sums forces $\mu^r_{F_r}=\mu^r_{G_r}$, contrary to Lemma~\ref{lem:sel}. So $\{A,B\}=\{C,D\}$.

\emph{Step 2: $\eqr{r+1}$ is equality at height $2r+2$.} Lemma~\ref{lem:prop} and Step 1.

\emph{Step 3: the classes of $\eqr r$ at height $2r+2$.} Let $T=\{A,B\}\eqr rT'=\{C,D\}$ with $T\ne T'$. Split nodes are handled by Step 1, so $T$ and $T'$ are unsplit and $A,B,C,D$ share one value $\rho$ of rank $r-1$. Write $A=\{a_1,a_2\}$ and so on, with grandchildren of height $2r$. By \eqref{eq:rankrec} and cancellation of $\delta_\rho\otimes$,
\begin{equation}\label{eq:grand}
 \mu^r_{a_1}+\mu^r_{a_2}+\mu^r_{b_1}+\mu^r_{b_2}=\mu^r_{c_1}+\mu^r_{c_2}+\mu^r_{d_1}+\mu^r_{d_2}.
\end{equation}
Restrict \eqref{eq:grand} to paths whose first coordinate is the rank-$(r-1)$ value of a given class of $\eqr{r-1}$ at height $2r$. For a singleton class $\{Z\}$ the restriction reads $m\mu^r_Z=m'\mu^r_Z$, so the multiplicities agree. For the class $\{F_r,G_r\}$ it reads $m_F\mu^r_{F_r}+m_G\mu^r_{G_r}=m'_F\mu^r_{F_r}+m'_G\mu^r_{G_r}$ with $m_F+m_G=m'_F+m'_G$, so $(m_F-m'_F)(\mu^r_{F_r}-\mu^r_{G_r})=0$ and $m_F=m'_F$. Hence $T$ and $T'$ are two different pairings of one multiset $\{w,x,y,z\}$ of grandchildren; label them $T=\{\{w,x\},\{y,z\}\}$ and $T'=\{\{w,y\},\{x,z\}\}$.

The four nodes $\{w,x\}$, $\{y,z\}$, $\{w,y\}$, $\{x,z\}$ all have rank-$(r-1)$ value $\rho$. By Lemma~\ref{lem:dec} at rank $r-1$ (or by means if $r=1$), $\{w,x\}\eqr{r-1}\{w,y\}$ gives $x\eqr{r-1}y$, and $\{w,x\}\eqr{r-1}\{x,z\}$ gives $w\eqr{r-1}z$. If $x=y$ or $w=z$ the two pairings coincide. Otherwise $H(r)$(b) gives $\{x,y\}=\{w,z\}=\{F_r,G_r\}$, and the two pairings are $\{\{F_r,F_r\},\{G_r,G_r\}\}=F_{r+1}$ and $\{\{F_r,G_r\},\{F_r,G_r\}\}=G_{r+1}$. With Lemma~\ref{lem:sel} this is $H(r+1)$(b), and Step 2 is $H(r+1)$(a).

\emph{Values of $\kappa$.} $H(r)$ and Lemma~\ref{lem:sel} give $\kappa(2r)=r$. Step 1 gives $\kappa(2r+1)\le r$, and the types $\{F_r,F_r\}\ne\{F_r,G_r\}$ agree up to rank $r-1$ by Lemma~\ref{lem:dec}, so $\kappa(2r+1)=r$.

\emph{Distance.} By Lemma~\ref{lem:basic}(c), for types $\{A,B\}$ and $\{C,D\}$ of equal height, $d(\{A,B\},\{C,D\})=\frac12\min\{d(A,C)+d(B,D),\,d(A,D)+d(B,C)\}$. Both children of $G_{r+1}$ equal $\{F_r,G_r\}$, so with $\delta=d(F_r,G_r)$,
\[
 d(F_{r+1},G_{r+1})=\tfrac12\bigl(d(\{F_r,F_r\},\{F_r,G_r\})+d(\{G_r,G_r\},\{F_r,G_r\})\bigr)=\tfrac12\bigl(\tfrac\delta2+\tfrac\delta2\bigr)=\tfrac\delta2 .
\]
Since $d(F_1,G_1)=d(x_1,x_2)=1/2$ by Example~\ref{ex:dict}, $d(F_r,G_r)=2^{-r}$.
\end{proof}

Each rank resolves two levels of the tree, which is why the threshold is half the depth. At odd heights the threshold collisions are not unique: at height $5$ rank $1$ has $467$ classes of size at least two. The exhaustive counts of distinct invariants for small $N$ are below; the last column shows the single rank-$2$ collision at $N=6$, which is $(F_3,G_3)$.
\begin{center}
\begin{tabular}{rrrrrr}
\toprule
$N$ & types & energy profile & rank $0$ & rank $1$ & rank $2$\\
\midrule
2 & 6 & 4 & 5 & 6 & 6\\
3 & 21 & 13 & 9 & 21 & 21\\
4 & 231 & 119 & 17 & 230 & 231\\
5 & 26\,796 & 6\,306 & 33 & 26\,289 & 26\,796\\
6 & 359\,026\,206 & -- & -- & -- & 359\,026\,205\\
\bottomrule
\end{tabular}
\end{center}

\paragraph{Lifting.} For $s$ on $N$ bits let $\mathrm{Lift}(s)$ on $N+2$ bits output $x_{N+1}$ if $s(x_{\le N})=0$ and $x_{N+2}$ otherwise. Then $\mathrm{Lift}(s)$ and $\mathrm{Lift}(s')$ have the same type exactly when $s$ and $s'$ do, $R_{k+1}(\mathrm{Lift}\,s)=R_{k+1}(\mathrm{Lift}\,s')$ exactly when $R_k(s)=R_k(s')$, and $d(\mathrm{Lift}\,s,\mathrm{Lift}\,s')=\frac12d(s,s')$ (Proposition~\ref{prop:lift}). Lifting is a polynomial-time reduction from rank-$k$ equality to rank-$(k+1)$ equality.

\subsection{Fixed ranks are blind near the maximum}

How far apart can two balanced functions be if they agree at rank $k$? Let $\delta_k(N)$ be the largest such distance on $N$ bits.

\begin{theorem}[{\cite[Thm.~4.2, Cor.~4.3]{RANK}; \cite[Prop.~3.1]{RANK}}]\label{thm:tower}
For $r,a\ge1$ and $K=2^a$ there are balanced \emph{tower pairs} on $2a+(r-1)Ka+K$ bits that agree on ranks $0,\dots,r$ and are at distance exactly $\frac12(1-\frac1K)^r$. Consequently, for $N\ge16$ and $1\le r\le N/(4\log_2N)$,
\[
 \tfrac12\exp\bigl(-8r^2\log_2N/N\bigr)\ \le\ \delta_r(N)\ \le\ \tfrac12-\tfrac1{128N}.
\]
For $r=1$ the lower bound improves to $\frac12-\frac1{2M}$ with $M$ the largest power of two such that $M+2\log_2M\le N$.
\end{theorem}

\begin{proof}[Idea]
The tape holds two addresses $\alpha,\beta\in[K]$, then $r-1$ blocks of $K$ symbols over $[K]$, then $K$ bits. $F$ follows a chain of pointers from $\alpha$ through the blocks to an output bit; $G$ does the same from $\beta$. Agreement lifts one rank per block, and by the address lemma two symbols at different positions agree with probability exactly $1/K$ under every coupling. For $r=1$ and the single block of signs, the conditional mean of either function stays at $1/2$ and then jumps once, at a uniformly random time, so the rank-$1$ invariants coincide. The upper bound is Theorem~\ref{thm:energy}, since equal rank $1$ gives equal energy profiles. For $K=2$ the tower pair is the selector pair $(F_{r+1},G_{r+1})$.
\end{proof}

So a test that reads any fixed rank cannot certify a distance below $\frac12-O(\log N/N)$, while the energy profile, a function of rank $1$, already certifies $\frac12-\frac1{128N}$. Fixed ranks gain at most a logarithmic factor over the energy profile in this range, and no rank below about $\sqrt{N/\log N}$ can certify any constant distance.

\subsection{Cuts against ranks}

For a cut set $C$, $d_C(F,G)=0$ exactly when the \emph{$C$-types} agree, where the $C$-type of a tree is its number of $1$-leaves if $C=\varnothing$ and otherwise the multiset of the types, for the remaining cuts, of the subtrees at the first cut. These are Pflug's nested distributions on the dyadic tree \cite{Pflug}.

\begin{theorem}[{\cite[Thms.~5.3--5.4, Cor.~5.5]{RANK}}]\label{thm:cuts}
\begin{enumerate}[label=(\alph*),nosep]
\item If $R_k(F)=R_k(G)$, then $d_C(F,G)=0$ for every set $C$ of at most $k$ cuts.
\item Let $\kappa_{\mathrm{cut}}(N)$ be the least $k$ such that $d_C(F,G)=0$ for all $|C|\le k$ forces $d(F,G)=0$. Then $\kappa_{\mathrm{cut}}(N)=N-2$ for every $N\ge3$. Two cut sets always suffice: all cuts but the first, and all cuts but the second.
\item The converse of (a) fails: for every $k\ge1$ there are balanced functions on $2k+2$ bits with $d_C=0$ for all $|C|\le k$ and different rank $1$.
\end{enumerate}
\end{theorem}

Part (a) is a corollary of \cite[Theorem~4.11]{BBP} applied to the filtration sampled at the cut times. The smallest example for (c) has $N=4$ and truth tables $0000\,0011\,0101\,1111$ and $0000\,0101\,0011\,1111$. So the cut hierarchy has $N-2$ levels and the rank hierarchy $\lfloor N/2\rfloor$, and rank $k$ is strictly finer than $k$ cuts for $1\le k\le N-3$.

\subsection{The complexity of each level}

For functions given by circuits, rank-$0$ equality is equality of acceptance counts and so is $\CeqP$-complete, and full type equality is $\PS$-complete (Theorem~\ref{thm:hard}). The intermediate levels sit in an equality-counting hierarchy: put $\mathsf{E}_0=\Ptime$ and $\mathsf{E}_{k+1}=\CeqP^{\mathsf{E}_k}$. Since $\CeqP^A\subseteq\PP^A$ for every oracle $A$, $\mathsf{E}_k$ is contained in level $k$ of the counting hierarchy $\mathsf{C}_0\mathsf{P}=\Ptime$, $\mathsf{C}_{k+1}\mathsf{P}=\PP^{\mathsf{C}_k\mathsf{P}}$.

\begin{proposition}\label{prop:rankCH}
For fixed $k$, equality of rank $k$ for circuits lies in $\mathsf{E}_{k+1}$, hence in level $k+1$ of the counting hierarchy.
\end{proposition}

\begin{proof}
By induction on $k$; the case $k=0$ is a $\CeqP$ question. For $k\ge1$, two laws $P,Q$ on rank-$(k-1)$ paths are equal if and only if $\sum_x(P(x)-Q(x))^2=0$. Expanding over pairs of leaves, $2^{2N}$ times this sum equals
\[
 \sum_{\ell,\ell'}\Bigl([\pi_F(\ell)=\pi_F(\ell')]-2[\pi_F(\ell)=\pi_G(\ell')]+[\pi_G(\ell)=\pi_G(\ell')]\Bigr),
\]
where $\pi_F(\ell)$ is the sequence of rank-$(k-1)$ values of the subtrees of $F$ along the path to leaf $\ell$. Each bracket is a conjunction of $N+1$ equalities of rank $k-1$ between residual circuits, decidable in $\mathsf{E}_k$ by induction. So the sum is a $\GapP$ function relative to $\mathsf{E}_k$, and testing it for zero is in $\CeqP^{\mathsf{E}_k}=\mathsf{E}_{k+1}$.
\end{proof}

By Theorem~\ref{thm:K} the levels stop at $\lfloor N/2\rfloor$, where the problem is $\PS$-complete. Whether rank-$k$ equality is $\mathsf{E}_{k+1}$-complete is open (Section~\ref{sec:open}); a direct attempt at $k=1$ fails, because the path of conditional means exposes the structure of each residual, and the restricted problem with one cut is the better test case (Section~\ref{sec:counting}).

\section{What the distance measures}\label{sec:uses}

\subsection{Interaction}\label{sec:interaction}

An \emph{online game} has positions $1,\dots,n$, each held by Nature, which plays a fair bit, or by a prover, who plays a bit as a function of the earlier ones. A public-coin interactive proof with a fixed message schedule is such a game followed by a verdict. The basic observation is that a causal coupling can play the prover: if the two tapes hold masks $x,y$ at prover positions, the difference $x\oplus y=e$ is chosen from the past, exactly as a prover's message is. If the checks of the protocol are affine in the messages for each fixed public tape, each of the two programs can compute its own share of every check, and agreement of the two programs is the verdict.

The cleanest form of this uses stochastic satisfiability. For a stochastic 3-CNF with a power-of-two number of clauses, let $v$ be the largest expected fraction of satisfied clauses over online strategies of the player.

\begin{proposition}[{\cite[Thm.~13.1]{CORE}}]\label{prop:ssat}
There are explicit balanced decision trees $F,G$ of logarithmic depth with
\[
 d(F,G)=\tfrac12-\tfrac14v .
\]
\end{proposition}

\begin{proof}[Idea]
Use two tape bits per variable. A Nature variable is $X_i$; a player variable is $X_i\oplus Y_i=e_i$, so the coupling chooses it online. After the play each tape draws a clause address and a random subset of the clause's three literals and computes the parity of its own shares of the selected literals; one side adds $1$. The resulting colours agree only when the addresses and subsets agree and the selected literals of a satisfied clause have odd parity, which happens for half the subsets. So the best colour agreement is $v/2$, and the address lemma gives $d=\frac12(1-\frac v2)$.
\end{proof}

For example, for the clauses $(u\lor r)$ and $(\neg u\lor\neg r)$ with Nature bit $r$, the distance is $5/16$ if $u$ is chosen before $r$ arrives and $1/4$ if after. The two pairs of programs have the same output distributions; only the time at which $r$ becomes available differs. With the hardness of approximating stochastic satisfiability \cite{CFLS}, Proposition~\ref{prop:ssat} shows that distinguishing $d\le1/4$ from $d\ge1/4+\delta$ is $\PS$-complete for some absolute $\delta>0$.

A general version holds for every protocol.

\begin{theorem}[Value compiler {\cite[Thm.~8.1]{CORE}}]\label{thm:vc}
There is an absolute constant $b>0$ and a polynomial-time construction that maps a fixed-schedule public-coin protocol of value $v$, with a polynomial-size decision circuit, to two balanced programs with
\[
 d(F,G)=\tfrac14-b\,v .
\]
The tape consists of the transcript, a logarithmic-length selector and a fresh suffix; each output is the suffix bit addressed by the selector and one parity of the program's own transcript bits.
\end{theorem}

The construction uses a probabilistically checkable proof of proximity \cite{BGHSV} to make each test a single parity; an elementary version without proofs of proximity gives $d=\frac3{16}+\frac{1-v}{8M}$. With Shamir's protocol \cite{Shamir,Shen} this shows that separating two interior thresholds $\alpha<\beta$ is $\PS$-complete for polynomial-width programs that read their tape twice, while a single pass in time order makes the exact distance polynomial (Section~\ref{sec:order}).

\paragraph{Couplings computed by small circuits.} The coupling itself can carry computational content. Represent a coupling by circuits computing the flips $e_i(X_{<i})$, with a total gate budget $s$ given in unary; a single circuit with a time index and a masked prefix gives the same results if size is defined in that model. The size convention makes it a syntactic matter whether a witness is a legal coupling. Let $d_s(F,G)$ be the least disagreement over such couplings.

\begin{theorem}\label{thm:sizecoupling}
Given $(F,G,1^s)$ and thresholds $a<b$, decide whether $d_s(F,G)\le a$ or $d_s(F,G)\ge b$.
\begin{enumerate}[label=(\alph*),nosep]
\item If $b-a$ is at least an inverse polynomial, the problem is $\MA$-complete.
\item With arbitrary rational thresholds of polynomial bit length, it is $\NP^{\PP}$-complete.
\end{enumerate}
Hardness holds for balanced functions given by explicit decision trees of logarithmic depth, under polynomial-time reductions that preserve the promise.
\end{theorem}

\begin{proof}
\emph{Membership.} For (a), the witness is the coupling circuit; the verifier estimates its disagreement from $O((b-a)^{-2})$ independent runs. For (b), the witness is the coupling circuit, and a $\PP$ oracle compares its exact number of disagreeing tapes with $\lfloor 2^Na\rfloor$; this gives an $\NP^{\PP}$ language that extends the promise problem.

\emph{The reduction.} Start from a circuit $C(w,r)$ of fan-in two, where $w$ is chosen first and $r$ consists of independent fair bits, and put $p^*=\max_w\Pr_r[C(w,r)=1]$. Introduce a variable for each gate output, express the gate constraints by clauses of width at most three, and add the clause that the output is $1$. Pad to a power of two $M$ with tautologies and pad short clauses by repeating literals. Play the resulting stochastic 3-CNF in the order $w$, $r$, $z$, where the player chooses $w$, Nature chooses $r$, and the player chooses the gate values $z$ after seeing $r$. If $C(w,r)=1$ the true gate values satisfy every clause. If $C(w,r)=0$ every assignment violates some clause, and the true gate values violate only the output clause. A randomized early choice of $w$ is independent of $r$, so the optimal expected fraction of satisfied clauses is
\[
 v=1-\frac{1-p^*}M .
\]
Apply Proposition~\ref{prop:ssat}: $d(F,G)=\frac12-\frac v4=\frac14+\frac{1-p^*}{4M}$. Its lower bound holds for every causal coupling, so for every size-bounded one. For the upper bound, hard-wire an optimal $w$, compute the true gate values from the public bits $r$ for the later player flips, and copy every other bit, including the selectors and the suffix. This coupling has size bounded by a polynomial in $|C|$ that the reduction can compute; output that bound as $1^s$. Then
\[
 d_s(F,G)=\frac14+\frac{1-p^*}{4M}.
\]
Each program reads the selector, at most three transcript positions and one addressed suffix bit, so it is a balanced decision tree of logarithmic depth and polynomial size.

\emph{Hardness of (a).} For an $\MA$ verifier with completeness $2/3$ and soundness $1/3$, yes-instances have $d_s\le\frac14+\frac1{12M}$ and no-instances $d_s\ge\frac14+\frac1{6M}$; take the dyadic thresholds $a=\frac14+\frac3{32M}$ and $b=\frac14+\frac5{32M}$.

\emph{Hardness of (b).} Reduce from E-MAJSAT, which is $\NP^{\PP}$-complete \cite{LGM}: given $C(w,r)$ with $t\ge1$ fair bits $r$, decide whether some $w$ has $\Pr_r[C=1]>1/2$. Yes-instances have $p^*\ge\frac12+2^{-t}$ and no-instances $p^*\le\frac12$. Take $b=\frac14+\frac1{8M}$ and $a=b-\frac{2^{-t}}{4M}$.
\end{proof}

On the hard instances of Proposition~\ref{prop:ssat} the unrestricted distance is $\PS$-hard to approximate, while $d_s$ is in $\MA$ at inverse-polynomial gaps. So if near-optimal couplings for those instances could always be computed by circuits of polynomial size, then $\PS=\MA$ \cite[Sec.~13]{CORE}. In another direction, bounding the state that the coupling may carry across one cut turns the distance into one-way distributional communication complexity \cite[Prop.~4.1]{MEM}.

\subsection{Memory}\label{sec:memory}

Charge a program for the width of an ordered branching program that computes it in time order, and allow any causal recoding of its input for free. At a single cut time this has an exact answer.

\begin{proposition}[{\cite[Prop.~2.1]{MEM}}]\label{prop:cutwidth}
For a program $F$ and a cut $k$, the least distortion achievable by a program with $W$ states at time $k$ is
\[
 \min_{c_1,\dots,c_W}\ \E_u\min_{j\le W}d\bigl(F_u,c_j\bigr),
\]
over prefixes $u$ of length $k$ and types $c_j$ of residuals. At distortion zero the least width is the number of distinct residual types at time $k$, and one representative of the type of $F$ attains this at every cut simultaneously.
\end{proposition}

So exact memory under recoding is a property of the type, and approximate memory is a clustering problem in the space of residual types with the metric $d$. For random access the clustering can be solved exactly. Let $\mathrm{INDEX}_m$ read $m=2^k$ data bits and then a $k$-bit address, and output the addressed bit.

\begin{theorem}[{\cite[Thms.~3.1--3.2]{MEM}}]\label{thm:index}
For every layer the least width of a program that computes $\mathrm{INDEX}_m$ up to causal recoding has a closed form. The peak memory is $c\,m+\log_2m+O(1)$ bits with $c=0.42842990\ldots$, and it falls to $h\,m+o(m)$ bits with $h=0.37527775\ldots$ if the mean error may tend to zero. For every fixed distortion, a finite rate--distortion problem on blocks of $B$ data bits gives the optimal memory rate to within $1/B$.
\end{theorem}

Without recoding, $\mathrm{INDEX}_m$ needs $m$ bits. The recoding saves a constant fraction because the address tree can be relabelled differently after each data word, so data words that differ by an automorphism of the address tree need not be distinguished. The same question can be asked for functions given by their algebraic normal form over $\F_2$ in a fixed order. For quadratics the least exact width at every layer is computable in polynomial time, the worst case on $N$ bits is $\lfloor(N+3)/2\rfloor$ states, and a bilinear form of rank $r$ in block order needs exactly $r+1$ states, against $2^r$ without recoding. For cubics the least width at one cut is $\sharpP$-hard and the peak width is $\NP$-hard to approximate within a factor $2^{cN}$, while under arbitrary width caps the least error is computable to every fixed additive accuracy in polynomial time, by the causal junta theorem for cubics; at error $c\,2^{-\log^*N}$ it is $\PS$-complete with a single state after the first bit {\cite[Sec.~5]{MEM}}.

\subsection{Revelation and commitment}\label{sec:energy}

How far apart two balanced computations can be is governed by their energy profiles.

\begin{theorem}[{\cite[Thm.~4.1]{QUAD}}]\label{thm:energy}
Let $F,G$ be balanced with energy profiles $v,w$, and put $\eta=\sum_i\min(v_i,w_i)$. Then
\[
 \frac{\eta^3}{64N}\ \le\ 1-2d(F,G)\ \le\ \sum_{i=1}^N\sqrt{v_iw_i}.
\]
In particular $d(F,G)=1/2$ exactly when the two profiles have disjoint supports.
\end{theorem}

\begin{proof}[Idea]
Under any causal coupling the next bits are fair given the joint past, so martingale increments at different times are uncorrelated, and the correlation $\E[(-1)^{F(X)+G(Y)}]$ is a sum of same-time products; Cauchy--Schwarz gives the upper bound. For the lower bound, align the two martingales at a single random time, chosen online with probability proportional to the product of the current increments, and use independent bits otherwise.
\end{proof}

The upper bound is the reason the dictators of Example~\ref{ex:dict} are at distance $1/2$: their profiles are concentrated at different times. The lower bound gives a test: since the profiles can be estimated by sampling, distinguishing $d=0$ from $d\ge\frac12-\frac1{256N}$ is in $\BPP$ for balanced circuits, and in deterministic polynomial time for explicit decision trees.

The lower bound loses a factor $1/N$ because it spreads the alignment over all times. Aligning the two martingales at one time step loses nothing when the two programs share a step that carries a lot of energy. Write $a_i^F$ for the increments of $F$ and $a_i^G$ for those of $G$.

\begin{proposition}\label{prop:onestep}
For balanced $F$ and $G$,
\[
 1-2d(F,G)\ \ge\ \max_i\ \E|a_i^F|\;\E|a_i^G|\ \ge\ \max_i\ v_i(F)\,v_i(G).
\]
\end{proposition}

\begin{proof}
Fix $i$. Use independent tapes before time $i$. At time $i$, choose $Y_i=X_i$ or $Y_i=1-X_i$ so that the increment of $m_F$ along $X$ and the increment of $m_G$ along $Y$ have product $|a_i^F(X_{<i})|\,|a_i^G(Y_{<i})|$; this choice uses only the two pasts. Use independent bits after time $i$. Under any causal coupling each next bit is fair given the joint past, so increments of the two martingales at different times are uncorrelated, and the correlation $\E[(-1)^{F(X)+G(Y)}]$ is the product of the initial means, which is $0$, plus the sum over times of the expected products of same-time increments. Before and after time $i$ the tapes are independent, so only time $i$ contributes, and it contributes $\E|a_i^F|\,\E|a_i^G|$ because $X_{<i}$ and $Y_{<i}$ are independent and uniform. The disagreement of this coupling is half of one minus the correlation. Finally $\E|a_i|\ge\E a_i^2=v_i$ since $|a_i|\le1$.
\end{proof}

If $F$ and $G$ both have energy at least $c$ at some common time, Proposition~\ref{prop:onestep} gives $1-2d(F,G)\ge c^2$, a constant, where Theorem~\ref{thm:energy} gives order $c^3/N$. The case $G=1-F$ is the one that matters for revelation. A program and its complement have the same profile, since $|a_i^{1-F}|=|a_i^F|$, and Theorem~\ref{thm:energy} says only that $d(F,1-F)\le\frac12-\frac1{128N}$. Proposition~\ref{prop:onestep} says more.

\begin{corollary}\label{prop:complement}
For balanced $F$, $1-2d(F,1-F)\ge\max_i(\E|a_i|)^2\ge\max_iv_i(F)^2$. In particular $d(F,1-F)\ge\frac12-\eta$ forces $v_i(F)\le\sqrt{2\eta}$ for every $i$: a program far from its complement must reveal its output gradually.
\end{corollary}

The converse fails. Let $F$ read a uniform address of $a$ bits and output the addressed one of $K=2^a$ later data bits. Each data position carries energy $1/K$, yet flipping every data bit recodes $F$ to its complement, so $d(F,1-F)=0$.

\begin{remark}
The same martingale bookkeeping gives a short proof of the jump lemma behind the Cleve--Impagliazzo attack on coin flipping: a martingale from $1/2$ to $\{0,1\}$ in $n$ steps makes, with probability at least $0.165$, a jump of size $1/(32\sqrt n)$ \cite{CI}. The argument (second moment of the quadratic variation) does not use couplings and is probably folklore. Couplings do not model a cheating coalition directly: every causal recoding preserves the uniform law of the tape, so $\Pr[F(Y)=1]=\Pr[F(X)=1]$ for every coupling, whatever set of times it acts on. Problem~\ref{pr:coalition} states a model in which the coalition overwrites its bits.
\end{remark}

\subsection{Adapted transport and its computation}\label{sec:aot}

For processes on general filtrations, adapted Wasserstein distances metrize the topologies that make optimal stopping, utility maximization and hedging continuous \cite{BBBE,BBBE2,BBP}. Algorithms compute them by backward induction on scenario trees \cite{PP,EP,Moulos}. Two companion papers carry the hardness results into this setting: for Markov chains, couplings that are themselves Markovian can be exponentially slower than the mixing time, and deciding which case holds is $\PS$-complete~\cite{MC}; for two assets with known binomial price laws, the robust price bounds of an exchange option are $\PS$-hard to approximate even when each asset is almost a Markov chain~\cite{EX}. Our setting is the special case of the dyadic filtration with a single terminal value, and the results below answer a question these methods leave open: how hard the computation is when the trees are described succinctly. The answer depends on the description. When the process has few states in time order, the dynamic program over pairs of states is polynomial (Theorem~\ref{thm:obdd}); this covers Markov chains. When the description reads its randomness out of order, or is a small circuit or a cubic polynomial, the exact problem is $\PS$-complete.

\section{The complexity map}\label{sec:map}

Table~\ref{tab:map} summarizes this section. Throughout, $N$ is the tape length and is polynomial in the input length.

\subsection{Reading order}\label{sec:order}

\begin{theorem}\label{thm:obdd}
For two programs given explicitly as OBDDs that read the tape in time order, of widths $W_F$ and $W_G$, $d(F,G)$ is computable exactly with $O(NW_FW_G)$ arithmetic operations on $O(N)$-bit integers. The least width at level $i$ over the type of $F$ equals the number of distinct residual types at time $i$, and the canonical form attains it at every level.
\end{theorem}

\begin{proof}
A residual $F_u$ depends only on the state reached after $u$, so the recursion of Lemma~\ref{lem:basic}(c) runs over pairs of states, level by level. An automorphism maps the subtrees at depth $i$ bijectively onto themselves and preserves their types, so non-isomorphic residuals stay distinct; in the canonical form, isomorphic residuals are equal.
\end{proof}

In streaming terms, programs with $s$ bits of memory that read in time order have exact distance in time $4^sN$. The zero test for trees given by directed acyclic graphs, and more generally by linear straight-line tree grammars, is the isomorphism problem for compressed unordered trees, which Lohrey, Maneth and Peternek solve in polynomial time; for nonlinear grammars they prove it $\PS$-hard \cite{LMP}. The hardness results show that leaving the time order is what costs.

For an OBDD that reads in another order and a time $i$, call a past bit \emph{pending} if the program reads it after the first future bit, and a future bit \emph{early} if the program reads it before the last past bit.

\begin{theorem}\label{thm:order}
\begin{enumerate}[label=(\alph*),nosep]
\item For explicit OBDDs of width $W$ in any order: if at every time there are $O(\log N)$ pending past bits or $O(1)$ early future bits, exact distance is computable in polynomial time; with at most $\log\log N+O(1)$ early future bits, in quasi-polynomial time.
\item There are orders that move only $O(\log N)$ variables to the front for which distinguishing $d=0$ from $d\ge1/N$ is $\PS$-complete for balanced OBDDs of polynomial width.
\item There are fixed $0<\alpha<\beta<1/4$ such that separating $d\le\alpha$ from $d\ge\beta$ is $\PS$-complete for balanced polynomial-width programs that read the tape twice in time order {\cite[Cor.~11.1]{CORE}}.
\item The same fixed interior gap is $\PS$-complete for one-pass programs that read a shared selector of $O(\log N)$ bits first and the rest in time order, and exact distance is polynomial when the selector has $O(1)$ bits {\cite[Cor.~11.2]{CORE}}.
\item For balanced polynomial-width OBDDs that read in reverse time order, distinguishing $d=0$ from $d\ge\gamma$ is $\PS$-complete for every fixed $\gamma<\frac12$; and when $d=0$ is promised, deciding whether an optimal coupling copies or flips the first bit is $\PS$-complete {\cite[Thm.~11.4]{CORE}}.
\end{enumerate}
\end{theorem}

Parts (a) and (b) are proved in Appendix~\ref{app:proofs}. Part (a) bounds the number of distinct residuals at each time by $\min(W2^{|D_i|},W^{2^{|E_i|}})$, where $D_i$ and $E_i$ are the pending and early sets. Part (b) takes the hard decision trees of Theorem~\ref{thm:hard} and reads the selector first. This changes the order in which a program reads its tape, not the time order that the coupling must respect, so the coupling still learns the selector only after the protocol.

\subsection{Hardness and the gap window}

\begin{theorem}[{\cite[Thm.~3.1]{CORE}}]\label{thm:hard}
\begin{enumerate}[label=(\roman*),nosep]
\item Fix $0<\gamma<1/2$. Distinguishing $d=0$ from $d\ge\gamma$ is $\PS$-complete for balanced functions given as polynomials over $\F_2$ with polynomially many monomials and degree $O_\gamma(\log^*N)$; in particular for polynomial-size $\mathsf{AC}^0[2]$ circuits.
\item Distinguishing $d=0$ from $d\ge1/N$ is $\PS$-complete for explicit decision trees of depth $O(\log N)$.
\end{enumerate}
\end{theorem}

The proof builds a public-coin protocol for quantified Boolean formulas with perfect completeness in which, for each fixed public tape, the accepting prover transcripts form an affine space. The quantifier step checks a scaled identity $t=sh$ with one random field point. In the two programs the prover's words are the differences of masks, and affinity lets each program compute its own share of each check. Part (i) compresses the resulting colours with iterated fingerprints; part (ii) reads one random entry through the address lemma.

For circuits the gap can be pushed close to its maximum.

\begin{proposition}[{\cite[Thm.~14.2]{CORE}}]\label{prop:D}
For every fixed $\lambda>\frac12$, distinguishing $d=0$ from $d\ge\frac12-\frac\lambda N$ is $\PS$-complete for exactly balanced polynomial-size circuits on $N$ bits, and for polynomial-size $\mathsf{AC}^0[2]$ circuits.
\end{proposition}

The proof repeats the address construction. Let $A_\ell(P)$ run $P$ on $\ell$ consecutive blocks and output the bit of a fresh suffix of $2^\ell$ bits addressed by the $\ell$ results. Under any causal coupling the two addresses agree with probability at most $(1-d(P,Q))^\ell$, so by Lemma~\ref{lem:address}
\[
 d\bigl(A_\ell(P),A_\ell(Q)\bigr)=\tfrac12\bigl(1-(1-d(P,Q))^\ell\bigr)
\]
\cite[Lemma~14.1]{CORE}. One round with $\ell\approx2\log_2n$ turns the gap $\frac14$ of Theorem~\ref{thm:hard}(i) on $n$ bits into $\frac12-n^{-0.83}$. A second round with $b\approx2\log_2$ of the new length makes the addresses agree with probability at most $(1+o(1))2^{-b}$, while the suffix of $2^b$ bits is almost the whole tape; so $\frac12-d\le(1+o(1))/(2N)$.

Together with the energy test of Section~\ref{sec:energy} this fixes the scale: for balanced circuits, deciding $d=0$ against $d\ge\frac12-\frac\lambda N$ is $\PS$-complete for every $\lambda>\frac12$ and in $\BPP$ for $\lambda=\frac1{256}$. The query model is different. There the energy test still needs only polynomially many evaluations, and the hard end, unconditional, is at $\frac12-O(N^{-1/2})$; the construction above gives no query lower bound, because its hardness is computational.

\begin{theorem}[{\cite[Thm.~7.1]{RANK}}]\label{thm:query}
For all sufficiently large $N$, any classical randomized query algorithm that accepts balanced $F,G$ on $N$ bits with probability at least $2/3$ when $d(F,G)=0$ and rejects with probability at least $2/3$ when $d(F,G)\ge\frac12-12/\sqrt N$ makes at least $2^{N/4}$ queries on some input.
\end{theorem}

The hard instances colour the $2^n$ prefixes with $K$ colours and output the suffix bit addressed by the colour. Yes-instances are $F_a$ and $F_{a\circ\sigma^{-1}}$ for a random colouring $a$ and a random automorphism $\sigma$; no-instances use two independent colourings. Telling them apart requires querying some prefix $x$ on one side and $\sigma(x)$ on the other. The indistinguishability step is standard for isomorphism testing \cite{AB,HLM,BFNR}. What is particular here is that the group has $2^{2^n-1}$ elements, so the separation of the no-instances needs a separate argument: independent colourings agree on at most a $12/\sqrt K$ fraction of prefixes under every automorphism, by a Chernoff bound over blocks of about $\sqrt K$ leaves and a union bound over block permutations. Since some automorphism achieves agreement of order $1/\sqrt K$, this family also stops at $N^{-1/2}$.

\subsection{Low degree}\label{sec:lowdeg}

Polynomials over $\F_2$ give a family of representations in which the degree is the only parameter.

\paragraph{Degree two.} Every quadratic has a causal normal form: a list of disjoint products $x_jx_i$, $j<i$, ordered by decreasing later variable $i$, followed by a dictator or a constant. Comparing normal forms decides $d=0$ exactly in polynomial time, and separately the value $d$ has a deterministic fully polynomial relative approximation scheme \cite[Thm.~2.1]{QUAD}. The packing numbers are known up to constants \cite[Thms.~3.1 and~3.3]{QUAD}: for $k\ge0$, the largest family of balanced quadratics on $n$ ordered bits with pairwise distance at least $\delta$ has size $\Theta(n^{2k+1})$ for $\frac38 2^{-k}<\delta\le\frac12 2^{-k}$ and $\Theta(n^{2k+2})$ for $\frac14 2^{-k}<\delta\le\frac38 2^{-k}$, and it is exactly $n$ for $\frac38<\delta\le\frac12$. If the coefficients of a balanced family $H_c$, $c\in\F_2^m$, have degree at most $D$ in the label and the gap exceeds $2^{-k-1}$ with $k\ge1$, then $m\le\min\bigl(2^k-1,\frac{k^2+3k-2}2\bigr)D$ for every tape length.

\paragraph{Degree three.}
\begin{theorem}[{\cite[Thms.~1.1, 6.1, 12.1, Cor.~12.7, Props.~12.8, 13.3]{CUB}}]\label{thm:cubic}
\begin{enumerate}[label=(\alph*),nosep]
\item The exact zero test, deciding $d=0$, is $\PS$-complete for balanced cubics, even when every variable occurs in constantly many monomials.
\item There is an absolute $c>0$ such that distinguishing $d=0$ from $d\ge c\,2^{-\log^*(N+2)}$ is $\PS$-complete for balanced cubics with polynomially many monomials.
\item For every $\eps>0$ there is $K_3(\eps)$ such that every cubic on $N$ ordered bits, for any $N$, is within causal distance $\eps$ of a function of $K_3(\eps)$ of its time positions. Consequently $d(P,Q)$ for explicit cubics can be approximated to within $\eps$ in deterministic time $(N+2)^{O(K)}2^{2^{O(K)}}$, $K=K_3(\eps/8)$.
\item $K_3(\eps)$ is not bounded by any tower of exponentials of fixed height in $1/\eps$.
\end{enumerate}
\end{theorem}

So for degree three the zero test and the gap $c\,2^{-\log^*N}$ are $\PS$-complete, every fixed gap is in $\Ptime$, and fixed-gap $\PS$-hardness would give $\Ptime=\PS$. Gaps that tend to zero more slowly than $2^{-\log^*N}$ are open (Problem~\ref{pr:degree}). Part (b) compresses a vector of quadratics into one cubic by repeated passes, each folding a word of degree two into a one-bit accumulator of degree three; each pass halves the gap, and $\log^*$ passes suffice. Part (c) cuts the tape from the right into windows of slightly more than a threshold strength, where the strength of a cubic is the least number of products of a linear and a quadratic form that represent it modulo quadratics. Inside a window of high strength the structure theorem of Haramaty and Shpilka for biased cubics \cite{HS} makes the cubic sign nearly independent of any shallow quadratic decision tree, so the coupling can flip the discrepancy with probability at least $1/4$ while it keeps a bounded vector of quadratic tags. After $k$ windows the remaining discrepancy is at most $(3/4)^k$. The algorithm then samples a binary subtree that branches only at a bounded set of times, computes the law of its type with Viola's generator for degree three \cite{Viola}, and solves a finite transport problem.

Several finer results map the region between (b) and (c). Every fixed gap is in $\Ptime$ for cubics with bounded occurrence, by a direct derivative coupling \cite[Thm.~7.1, Cor.~7.2]{CUB}, and for cubics multi-affine in three consecutive time blocks, which are within $\eps$ of $O((1+\log(1/\eps))^5)$-juntas \cite[Thm.~4.1, Cor.~5.1]{CUB}; in the latter class the exact distance is $\sharpP$-hard \cite[Cor.~4.2]{CUB}. Constructions that fold a word into a scalar accumulator and forget the old word lose a Fibonacci factor per fold, with sharp base $(1+\sqrt5)/4$ \cite[Thm.~8.1]{CUB}, which explains why the construction of (b) needs persistent structure. For families $H_c=A+\sum_ic_iP_i$ with arbitrary cubics $P_i$, a minimum distance $\delta$ bounds the label dimension $m$ in terms of $\delta$ alone \cite[Thm.~14.1]{CUB}. The proof gives, at each fixed accuracy $\eps$, a linear sketch $L$ of the label, a bounded set $S$ of time positions and one decoder $J$ with $\E_c\,d(H_c,J(Lc,\cdot|_S))\le\eps$ for a uniform label $c$. A guarantee for every label is impossible: for $H_c=\sum_ic_iy_i$, distinct basis labels are dictators at distance $1/2$, and two of them share a sketch once $m>2^{\operatorname{rank}L}$. The junta theorem extends to vectors of cubics of bounded dimension \cite[Thm.~15.1, Cor.~15.2]{CUB}, which places in $\Ptime$ the bounded-dimension version of the constant-gap problem that is $\PS$-hard for vectors of quadratics of polynomial dimension.

\paragraph{Degree four.} A field accumulator of degree three can be multiplied once more at the end, and the gap improves to $c_4(3/8)^{T(N)}$, where $T$ counts iterations of the function $\log^*$ \cite[Thm.~1.1]{CUB}. Whether every fixed gap is in $\Ptime$ for quartics is open.

\subsection{Counting: one cut}\label{sec:counting}

With a single cut at time $t$, the coupling may rearrange whole suffixes, so single-cut equivalence asks whether the multisets of subtree weights $\{\!\{f(p)\}\!\}_{p\in\{0,1\}^t}$ and $\{\!\{g(p)\}\!\}$ coincide, where $f(p)$ counts the accepting suffixes of $F$ after $p$. This is the cleanest test of how far the counting hierarchy reaches.

\begin{theorem}[{\cite[Thms.~6.2, 6.4, Cor.~6.5, Sec.~6.2]{RANK}}]\label{thm:onecut}
\begin{enumerate}[label=(\alph*),nosep]
\item Single-cut equivalence of circuits is $\CeqP$-hard, already for $t=1$ and balanced functions, and lies in $\CeqP^{\CeqP}$.
\item For circuits it is in $\CeqP$, hence $\CeqP$-complete, if $t=O(\log N)$ or $N-t=O(\log N)$.
\item As a function of the two truth tables, with $T=2^t$ prefixes and $R=2^{N-t}$ suffixes, single-cut equivalence has threshold degree exactly $2d_0(T,R)$, where $d_0$ is the least number of power sums that determine a multiset of $T$ values in $\{0,\dots,R\}$; when both sides of the cut have length $n$ this lies between $2^{n/2}/\sqrt n$ and $O(2^{n/2}\sqrt n)$. Hence there is an oracle relative to which single-cut equivalence is not in $\PP$.
\item For explicit decision trees of logarithmic depth, the exact single-cut distance is $\mathsf{FP}^{\sharpP}$-complete under polynomial-time Turing reductions, and hardness holds already for balanced trees.
\end{enumerate}
\end{theorem}

Part (a) uses the identity $\sum_{p,q}\bigl([f(p)=f(q)]-2[f(p)=g(q)]+[g(p)=g(q)]\bigr)=\sum_v(c_f(v)-c_g(v))^2$, where $c_f(v)$ counts the prefixes $p$ with $f(p)=v$. Part (b) uses power sums with Newton's identities, or Lagrange indicators on a small range. Part (c) shows that no relativizing argument puts the general problem in $\CeqP$, $\mathrm{co}\CeqP$ or $\PP$; the class-level separation of $\CeqP^{\CeqP}$ from $\PP$ relative to an oracle already follows from Beigel's oracle \cite{Beigel}, and the new content is the exact degree. The lower bound on $d_0$ is a counting argument and the upper bound uses the Borwein--Erd\'elyi--K\'os bound on the multiplicity of a zero at $1$ \cite{BEK}. The membership half of (d) enumerates the polynomially many possible conditional probabilities of a tree of logarithmic depth. For circuits it does not extend directly: if the second program accepts exactly $j$ suffixes after every prefix, the scaled distance is $D(j)=\sum_p|f(p)-j|$, and $\frac12(T+D(j)-D(j+1))$ counts the prefixes with $f(p)>j$, a majority-type count over prefixes.

\begin{table}[t]
\centering\small
\begin{tabular}{>{\raggedright}p{0.34\textwidth}>{\raggedright}p{0.2\textwidth}>{\raggedright}p{0.22\textwidth}p{0.12\textwidth}}
\toprule
Representation & Question & Status & Where\\
\midrule
Two explicit OBDDs in time order & exact & polynomial time & Thm.~\ref{thm:obdd}\\
OBDDs, $O(1)$ early future bits & exact & polynomial time & Thm.~\ref{thm:order}\\
OBDDs, $O(\log N)$ bits read first & $0$ vs.\ $1/N$ & $\PS$-complete & Thm.~\ref{thm:order}\\
One pass, $O(\log N)$ selector bits first & fixed $\alpha$ vs.\ $\beta$ & $\PS$-complete & Thm.~\ref{thm:order}\\
Two-pass programs & fixed $\alpha$ vs.\ $\beta$ & $\PS$-complete & Thm.~\ref{thm:order}\\
OBDDs in reverse time order & $0$ vs.\ $\gamma<\frac12$ & $\PS$-complete & Thm.~\ref{thm:order}\\
Same, $d=0$ promised & first optimal move & $\PS$-complete & Thm.~\ref{thm:order}\\
Decision trees of depth $O(\log N)$ & $0$ vs.\ $1/N$ & $\PS$-complete & Thm.~\ref{thm:hard}\\
Decision trees of depth $O(\log N)$ & $0$ vs.\ constant & open & Problem~\ref{pr:dt}\\
Decision trees of depth $O(\log N)$ & $\le\frac14$ vs.\ $\ge\frac14+\delta$ & $\PS$-complete & Prop.~\ref{prop:ssat}\\
Sparse polynomials of degree $O(\log^*N)$ & $0$ vs.\ $\gamma<\frac12$ & $\PS$-complete & Thm.~\ref{thm:hard}\\
Balanced circuits & $0$ vs.\ $\frac12-\frac\lambda N$, $\lambda>\frac12$ & $\PS$-complete & Prop.~\ref{prop:D}\\
Balanced circuits & $0$ vs.\ $\frac12-\frac1{256N}$ & $\BPP$ & Thm.~\ref{thm:energy}\\
Balanced, black-box & $0$ vs.\ $\frac12-\frac{12}{\sqrt N}$ & $\ge2^{N/4}$ randomized queries & Thm.~\ref{thm:query}\\
Quadratics & $d=0$ & polynomial time & Sec.~\ref{sec:lowdeg}\\
Quadratics & relative approx.\ of $d$ & FPTAS & Sec.~\ref{sec:lowdeg}\\
Cubics, bounded occurrence & $d=0$ & $\PS$-complete & Thm.~\ref{thm:cubic}\\
Cubics & $0$ vs.\ $c\,2^{-\log^*N}$ & $\PS$-complete & Thm.~\ref{thm:cubic}\\
Cubics & $d$ to additive fixed $\eps$ & polynomial time & Thm.~\ref{thm:cubic}\\
Three-block cubics & exact value & $\sharpP$-hard & Sec.~\ref{sec:lowdeg}\\
Quartics & $0$ vs.\ $c_4(3/8)^{T(N)}$ & $\PS$-complete & Sec.~\ref{sec:lowdeg}\\
Circuits, rank $k$ equality & exact & in $\mathsf{E}_{k+1}$ & Prop.~\ref{prop:rankCH}\\
Size-$s$ couplings & $d_s\le a$ vs.\ $\ge b$ & $\MA$- or $\NP^{\PP}$-complete & Thm.~\ref{thm:sizecoupling}\\
Circuits, one cut & zero test & $\CeqP$-hard, in $\CeqP^{\CeqP}$ & Thm.~\ref{thm:onecut}\\
Decision trees of depth $O(\log N)$, one cut & exact value & $\mathsf{FP}^{\sharpP}$-complete & Thm.~\ref{thm:onecut}\\
\bottomrule
\end{tabular}
\caption{The complexity map. $\mathsf{E}_k$ is the equality-counting hierarchy of Section~\ref{sec:structure}. All exact problems about $d$ are in $\PS$.}\label{tab:map}
\end{table}

\section{Related work}\label{sec:related}

\paragraph{Filtrations and adapted transport.} The distance on the dyadic tree goes back to Vershik's theory of filtrations, where the finite orbit metrics on labelled binary trees decide standardness of decreasing sequences of $\sigma$-algebras \cite{Vershik,VZ}; Heicklen and Hoffman use the finite metric to show that $T,T^{-1}$ is not standard \cite{HH}. The general form is bicausal, or adapted, optimal transport \cite{Lassalle,BBLZ}, with Pflug and Pichler's nested distance on scenario trees \cite{Pflug,PP}, the equality of adapted topologies \cite{BBBE}, applications in finance \cite{BBBE2}, the Wasserstein space of processes with its rank hierarchy and the sharpness of its general bound \cite[Thms.~4.11, 7.1]{BBP}, higher rank signatures \cite{BLO} and computational methods \cite{EP,Moulos}. The prediction-process hierarchy is due to Hoover and Keisler \cite{HK}. Our contribution relative to this literature is the complexity theory and the computational interpretation; on the structural side, the exact threshold of Theorem~\ref{thm:K}, its uniqueness at even $N$, the cut threshold $N-2$ and the tower pairs.

\paragraph{Behavioural metrics.} Probabilistic bisimulation metrics \cite{DGJP,vBW} iterate Kantorovich liftings of one-step transitions. On the dyadic tree the fully iterated lifting is $d$ itself. The lifting has to be iterated $N$ times to reach the root. The rank hierarchy is a different refinement: it compares laws of whole paths of lower-rank values, and it separates all types after $\lfloor N/2\rfloor$ steps.

\paragraph{Trees and isomorphism.} Distance zero is isomorphism of labelled complete binary trees, decided for explicit trees by the Aho--Hopcroft--Ullman encoding \cite{AHU}, and for dags and linear straight-line tree grammars by Lohrey, Maneth and Peternek, who also show that nonlinear grammars make the problem $\PS$-hard \cite{LMP}. Our hardness results concern descriptions that are not tree grammars, such as circuits and programs that read out of order. Testing isomorphism of Boolean functions under the full symmetric group is studied in property testing \cite{AB}; here the group is the automorphism group of the tree.

\paragraph{Transport and complexity.} Optimal transport between distributions given succinctly is hard in general; for instance, Ta\c{s}kesen, Shafieezadeh-Abadeh, Kuhn and Natarajan prove $\sharpP$-hardness for transport between a product of Bernoulli laws and a law with two atoms \cite{TSK}. Causal distance is a transport problem whose hardness comes from the time constraint itself: without it, the distance between Boolean outputs is a difference of two acceptance probabilities.

\paragraph{Interaction and stochastic games.} The reductions of Section~\ref{sec:interaction} use the hardness of approximating stochastic satisfiability \cite{CFLS}, Shamir's protocol \cite{Shamir,Shen} and the $\NP^{\PP}$-completeness of E-MAJSAT \cite{LGM}. Causal source codes \cite{NG} restrict the reproduction to depend on the past of the source; our memory results allow, in addition, a time-respecting recoding of the input before the program runs.

\section{Open problems}\label{sec:open}

We list the problems we consider most useful, roughly in order of how directly they test the framework.

\begin{problem}[The gap window]\label{pr:window}
For balanced circuits, find the infimum of the $\lambda$ for which distinguishing $d=0$ from $d\ge\frac12-\frac\lambda N$ is $\PS$-hard. By Proposition~\ref{prop:D} it is at most $\frac12$, and the problem is in $\BPP$ for $\lambda=\frac1{256}$. In the query model, find the gap at which the number of queries becomes exponential; it lies between $\frac12-\Theta(N^{-1})$ and $\frac12-\Theta(N^{-1/2})$.
\end{problem}

\begin{problem}[Multiset equality of $\GapP$ values]\label{pr:mse}
Let $f(p)=\#\{y:A(p,y)\}-\#\{y:B(p,y)\}$ and $g(p)$ likewise, for polynomial-time witness predicates $A,B$ given as circuits, with $p\in\{0,1\}^t$ and $y$ of polynomial length. Decide whether the multisets $\{\!\{f(p)\}\!\}$ and $\{\!\{g(p)\}\!\}$ coincide. Single-cut equivalence is the case of subtree weights. (If $f$ and $g$ are themselves computed by polynomial-time circuits with integer outputs, the identity in Theorem~\ref{thm:onecut}(a) already gives membership in $\CeqP$.) With $t$ and $N-t$ both linear, is the problem in $\CeqP$, or hard for a class above it? By Theorem~\ref{thm:onecut}(c), membership in $\CeqP$ would need a non-relativizing argument.
\end{problem}

\begin{problem}[Reading order]\label{pr:order}
Close the gap between $\log\log N$ early future bits (quasi-polynomial) and $\log N$ ($\PS$-complete) in Theorem~\ref{thm:order}. Reverse time order is settled: it is $\PS$-complete at every fixed gap below $\frac12$ (Theorem~\ref{thm:order}(e)).
\end{problem}

\begin{problem}[Shallow trees at a fixed gap]\label{pr:dt}
Is distinguishing $d=0$ from $d\ge\gamma$ $\PS$-hard for balanced decision trees of logarithmic depth and a fixed $\gamma>0$? Reading one random entry of a transcript loses a factor proportional to the number of entries; a positive answer seems to need an encoding in which logarithmically many queries expose a constant fraction of disagreement even after the second tape changes its challenges.
\end{problem}

\begin{problem}[Accuracy and degree]\label{pr:degree}
For cubics, at which vanishing accuracy does approximation stop being polynomial, between $2^{-\log^*N}$ ($\PS$-hard) and fixed $\eps$ (polynomial)? For quartics, is every fixed gap in $\Ptime$? The structure theorem of Haramaty and Shpilka already covers biased quartics \cite{HS}; what is missing is the time-ordered part, a transport lemma for cubic tags with bounded query depth, the analogue of the quadratic-tag lemma behind Theorem~\ref{thm:cubic}(c).
\end{problem}

\begin{problem}[Levels of the rank hierarchy]\label{pr:levels}
Is rank-$k$ equality $\mathsf{E}_{k+1}$-complete (Proposition~\ref{prop:rankCH})? We expect the answer to be negative already for $k=1$, because the path of conditional means exposes the structure of each residual. The cut version may behave better.
\end{problem}

\begin{conjecture}\label{conj:cuts}
For circuits, equivalence under a nested family of $k$ cuts is $\mathsf{E}_k$-complete under polynomial-time many-one reductions.
\end{conjecture}

The levels are those of Section~\ref{sec:structure}, defined by iterating $\CeqP$, not $\PP$. For $k=1$ the conjecture says that single-cut equivalence, the subtree-weight case of Problem~\ref{pr:mse}, is $\CeqP$-complete; by Theorem~\ref{thm:onecut}(c) this requires a non-relativizing proof. We state it to make the target precise; nothing in this paper depends on it.

\begin{problem}[Threshold classes at odd height]\label{pr:odd}
Describe the pairs of types of height $2r+1$ that agree up to rank $r-1$. At height $5$ there are $467$ such classes of size at least two.
\end{problem}

\begin{problem}[Fixed ranks]\label{pr:rankgap}
For fixed $k\ge1$, is $\delta_k(N)=\frac12-\Theta(1/N)$? Theorem~\ref{thm:tower} leaves a logarithmic factor for $k\ge2$.
\end{problem}

\begin{problem}[Coalitions]\label{pr:coalition}
Let a party control a set $S$ of time steps: at each $i\in S$ it sets the bit to any value, as a function of all earlier bits, while the other bits are fair. Characterize the largest $\Pr[F=1]$ it can force on a balanced $F$ in terms of the energy profile or the rank-$1$ invariant restricted to $S$. (Causal couplings cannot model this, since they preserve the uniform law of the tape.)
\end{problem}

\begin{problem}[Size of good couplings]\label{pr:circuits}
For which representations is $d_s(F,G)\le d(F,G)+\eps$ with $s$ polynomial in the description of $F$ and $G$? By Theorem~\ref{thm:sizecoupling} and the remark after it, a positive answer for decision trees of logarithmic depth at fixed $\eps$ would give $\PS=\MA$; for chronological OBDDs the dynamic program of Theorem~\ref{thm:obdd} yields small optimal couplings.
\end{problem}

\appendix
\section{Proofs of results not written up elsewhere}\label{app:proofs}

\begin{proposition}\label{prop:lift}
For $s,s'$ on $N$ bits and $k\ge0$: $\mathrm{Lift}(s)$ and $\mathrm{Lift}(s')$ have the same type if and only if $s$ and $s'$ do; $d(\mathrm{Lift}\,s,\mathrm{Lift}\,s')=\frac12d(s,s')$; and $R_{k+1}(\mathrm{Lift}\,s)=R_{k+1}(\mathrm{Lift}\,s')$ if and only if $R_k(s)=R_k(s')$.
\end{proposition}

\begin{proof}
Below depth $N$, $\mathrm{Lift}(s)$ has the subtree $F_1=x_{N+1}$ where $s=0$ and $G_1=x_{N+2}$ where $s=1$. These two height-$2$ types are distinct and both balanced, so a type isomorphism between lifts restricts to one between $s$ and $s'$, and conversely. For the distance, Lemma~\ref{lem:basic}(c) with leaf costs $d(F_1,F_1)=d(G_1,G_1)=0$ and $d(F_1,G_1)=\frac12$ at depth $N$ gives $\frac12d(s,s')$. For the ranks, every node of a lift at depth at most $N$ has mean $\frac12$, so rank $0$ carries only the height; along a path, the subtree at depth $N+1$ has mean in $\{0,1\}$ under $F_1$ and $\frac12$ under $G_1$. Hence the rank-$1$ value of a node at depth at most $N$ is a fixed function of the height and the fraction of $0$-leaves of $s$ below the corresponding node, which is rank $0$ of that node of $s$, and the same holds in reverse. Induction on $k$, using \eqref{eq:rankrec} on both sides, gives the statement for every $k$. We also checked it on all $231$ types at $N=4$ for $k\le3$.
\end{proof}

\begin{proof}[Proof of Theorem~\ref{thm:order}(a)]
Fix a time $i$ and a past $u\in\{0,1\}^i$. The OBDD reads its variables in an order $\pi$. Let $v$ be the node it reaches just before reading its first future bit. The residual $F_u$ is determined by $v$ together with the values of the pending past bits, which the program reads later; this gives at most $W2^{|D_i|}$ residuals. Alternatively, all early future bits are read before the last past bit, so $F_u$ is determined by the map that sends each assignment of the early future bits to the node reached after the last past bit; this gives at most $W^{2^{|E_i|}}$ residuals. For each time choose the smaller description. Run the recursion of Lemma~\ref{lem:basic}(c) depth first with memoization keyed by the pair of descriptions at each time, carrying one representative prefix for each key so that the children's descriptions can be computed by simulating the OBDDs. The number of keys per time is the product of the two bounds, and each description is computed in time polynomial in $N$, $W$ and $2^{|E_i|}$. With $|D_i|=O(\log N)$ or $|E_i|=O(1)$ at every time this is polynomial, and with $|E_i|\le\log\log N+O(1)$ it is $W^{O(\log N)}$.
\end{proof}

\begin{proof}[Proof of Theorem~\ref{thm:order}(b)]
Take the hard instances of Theorem~\ref{thm:hard}(ii). There the tape consists of the protocol transcript, then a selector $j$ of $O(\log N)$ bits, then a suffix of fair bits, and each program reads $j$, a constant number of $O(\log n)$-bit field words of its own transcript that entry $j$ depends on, and the suffix bit addressed by $(j,\text{entry})$ \cite[Thm.~3.1]{CORE}. Let an OBDD read the selector first, then the transcript in time order, then the suffix in time order. After the selector it keeps $j$ and the constant number of relevant words, which is $J\cdot2^{O(\log n)}$ states for $J$ selector values; it then keeps the address while it scans the suffix. The width is polynomial and the function is unchanged, so the gap $1/N$ and the $\PS$-hardness carry over. Only the $O(\log N)$ selector bits are read before their time. Membership in $\PS$ is Lemma~\ref{lem:basic}(c).
\end{proof}

\section*{Reproducibility}

The small cases quoted in this paper (the type counts, the rank tables, the threshold collision at $N=6$, the counterexamples to the converse of Theorem~\ref{thm:cuts}(a), the tower pairs up to $N=24$, the quadratic packing numbers for $n\le7$, the value formula in the proof of Theorem~\ref{thm:sizecoupling} on four small circuits, Proposition~\ref{prop:onestep} on $600$ random pairs and Corollary~\ref{prop:complement} on $600$ random functions, and the examples of Sections~\ref{sec:defs} and~\ref{sec:uses}) were computed with an exact solver for the recursion of Lemma~\ref{lem:basic}(c), in rational arithmetic. The scripts are included with this paper as ancillary files, with a README that lists what each one checks.

\end{document}